\documentclass[aps,prl,reprint,superscriptaddress,floatfix,nofootinbib,colorlinks=true,linkcolor=blue,citecolor=blue,urlcolor=blue]{revtex4-2}
\usepackage{amsmath}
\usepackage{amssymb}
\usepackage{graphicx}
\usepackage{bm}
\usepackage{makecell,orcidlink}
\usepackage{hyperref}
\usepackage{comment}
\newcommand{\dd}{\mathrm{d}}
\newcommand{\ellr}{\ell_r}
\graphicspath{{figures/}}

\begin{document}

\title{Searching for a diffusing target with resetting}

\author{Mintu Karmakar\,\orcidlink{0000-0003-1037-2580}}
\email{mkarmakar094@ucas.ac.cn, mkarmakar094@ub.edu}
\affiliation{Wenzhou Institute of the University of Chinese Academy of Sciences, Wenzhou, Zhejiang 325011, China.}
\affiliation{School of Physical Sciences, University of Chinese Academy of Sciences, Beijing 100049, China.}
\affiliation{Faculty of Mathematics and Physics, University of Ljubljana, 1000 Ljubljana, Slovenia.}
\affiliation{Departament de F\'isica de la Mat\`eria Condensada, Universitat de Barcelona, Mart\'i i Franqu\`es 1, E08028 Barcelona, Spain.}

\begin{abstract}
Stochastic resetting makes the mean time for a diffusing searcher to find a fixed target finite and optimizable. We show that this fails as soon as the target diffuses: capture is certain, but its mean time diverges because the survival probability decays as $A\,t^{-1/2}$. We obtain $A$ exactly from a zero mode of the backward operator. For a slow target the searcher acts as an absorbing trap of size $\ell_r[\ln(D_s/D_t)+2\gamma_E]$ and $A$ vanishes with an essential singularity. Typical capture times remain optimizable, with an optimal rate that grows with target mobility.
\end{abstract}

\maketitle

Many search processes are punctuated by returns to a base: foragers revisit their nest, stalled molecular and computational processes are restarted, and lost hikers walk back to the trailhead~\cite{EvansMajumdarSchehr2020}. The minimal model, a Brownian searcher reset to its starting point at constant rate $r$, has become a paradigm of nonequilibrium statistical physics~\cite{EvansMajumdar2011PRL,EvansMajumdar2011JPA,EvansMajumdarSchehr2020}. Its central result is that resetting turns the infinite mean first-passage time (MFPT) of free diffusion to a fixed target at distance $L$ into a finite one, minimized at $rL^2/D_s=2.5396$~\cite{EvansMajumdar2011PRL}. Optimal restart is universal when completion times fluctuate strongly~\cite{Reuveni2016,PalReuveni2017}, and it has been observed with optically trapped colloids~\cite{TalFriedman2020,Besga2020}.

Targets, however, rarely sit still: prey flees, binding partners diffuse, sources drift. Mobile targets without resetting are classic ``lion--lamb'' capture problems~\cite{KrapivskyRedner1996,RednerKrapivsky1999,Redner2001,BrayMajumdarSchehr2013}. With resetting, attention has focused on settings in which the target is itself reset or confined: searcher and target reset together~\cite{SinghSingh2022}, the prey resets~\cite{EvansMajumdarSchehr2022,MercadoVasquezBoyer2018}, the predator resets to the prey's past positions~\cite{ToledoMarin2019}, or the target is harmonically confined~\cite{Taitelbaum2026}. In all of these cases the mean capture time is finite.

Here we solve the simplest open case, a freely diffusing target hunted by a resetting searcher, and find that it behaves qualitatively differently. (i)~Capture is certain, yet the mean capture time is infinite for every target diffusivity $D_t>0$ and every $r$. (ii)~The survival probability decays as $A\,t^{-1/2}$, with $A$ given exactly by a zero mode of the backward operator; the resetting searcher acts as an effective absorbing trap. (iii)~For a slow target the trap size is $\ellr[\ln(D_s/D_t)+2\gamma_E]$ and $A$ has an essential singularity, so the divergence is practically invisible. (iv)~Typical times remain optimizable, with an optimal rate that grows with target mobility.

\begin{figure}[t]
\includegraphics[width=\columnwidth]{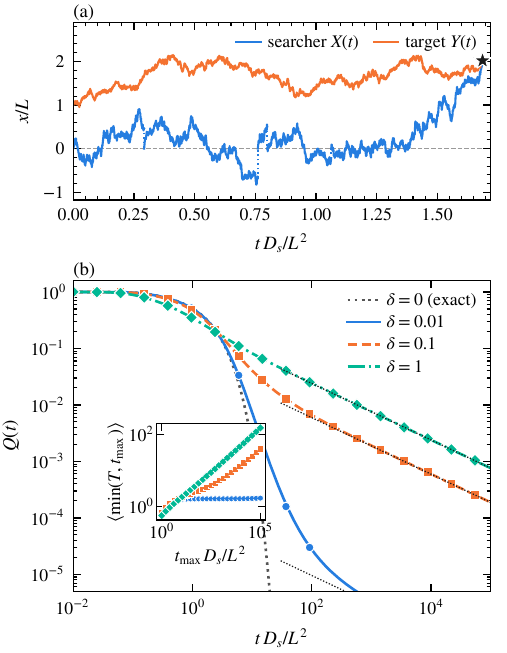}
\caption{(a) Sample trajectories of the resetting searcher $X(t)$ (resets as dotted jumps, which do not count as encounters) and of the diffusing target $Y(t)$ for $\lambda=2$, $\delta=0.3$; the star marks the encounter. (b) Survival probability $Q(t)$ for $\lambda=rL^2/D_s=2$ and several $\delta=D_t/D_s$: solution of Eq.~\eqref{eq:backward} (lines), exact event-driven Monte Carlo ($N=2\times10^{6}$, symbols), fixed-target result~\cite{EvansMajumdar2011PRL,AbateWhitt2006} (dotted), and $A\,t^{-1/2}$ with $A$ from Eq.~\eqref{eq:zeromode} (thin dotted). Inset: the truncated mean $\langle\min(T,t_{\max})\rangle$ grows as $2A\sqrt{t_{\max}}$ (lines), i.e., $\langle T\rangle=\infty$.}
\label{fig:survival}
\end{figure}

\textit{Model.}---The searcher $X(t)$ diffuses with coefficient $D_s$ and is reset to $X=0$ at rate $r$; the target $Y(t)$ diffuses with $D_t$ and starts at $Y(0)=L>0$. Capture occurs when the trajectories meet by continuous motion; a reset jump across the target is not an encounter, as in Ref.~\cite{Taitelbaum2026}. Figure~\ref{fig:survival}(a) shows a typical realization. The searcher is repeatedly pulled back to the origin while the target wanders away, here to about $2L$, and the capture happens on the longest excursion without a reset. We use units of $L$ and $L^2/D_s$, so the model has two parameters, $\lambda=rL^2/D_s$ and $\delta=D_t/D_s$; $\ellr=\sqrt{D_s/r}=L/\sqrt{\lambda}$ is the resetting length. The survival probability $Q(x,y,t)$ obeys the backward equation
\begin{equation}
\partial_t Q=D_s\partial_x^2Q+D_t\partial_y^2Q+r\,[Q(0,y,t)-Q(x,y,t)]
\label{eq:backward}
\end{equation}
on the plane minus the line $x=y$, where $Q=0$, with $Q(x,y,0)=1$. We write $Q(t)\equiv Q(0,L,t)$. We solve Eq.~\eqref{eq:backward} numerically on a graded grid that resolves the absorbing line exactly, and we simulate the process with an exact event-driven algorithm~\cite{Bhat2016} that, unlike fixed-step schemes~\cite{Mannella1999}, has no time-step error~\cite{SM}.

\textit{Infinite mean.}---Capture is certain because the target is recurrent: it returns to within $\ellr$ of the origin infinitely often, and each return offers a capture chance bounded away from zero~\cite{SM}. The mean is nevertheless infinite. During each inter-reset interval the searcher's maximum exceeds $m$ with probability $e^{-m/\ellr}$. A Borel--Cantelli-type argument therefore shows that, with probability $p_0>0$, the searcher stays below $f(s)=L/2+c\,\ellr\ln(1+2rs)$ at all times if $c>1$~\cite{SM}. Since the two particles are independent,
\begin{equation}
Q(t)\;\ge\;p_0\,\mathrm{Prob}\big[Y(s)>f(s),\,0\le s\le t\big]\;\asymp\;t^{-1/2},
\label{eq:bound}
\end{equation}
where the last step uses the integral test for Brownian motion with a moving boundary, $\int^\infty f(s)\,s^{-3/2}\dd s<\infty$~\cite{Uchiyama1980,AurzadaKramm2013}. Hence $\langle T\rangle=\int_0^\infty Q(t)\,\dd t=\infty$ for all $D_t>0$. The fixed target, $\delta=0$, is the only exception, because a static target cannot outrun the logarithmically growing range of the searcher.

\textit{Exact tail amplitude.}---At late times a surviving target is typically at $|Y|\sim\sqrt{D_t t}\gg\ellr$, while the searcher has relaxed to the stationary density $e^{-|x|/\ellr}/2\ellr$~\cite{EvansMajumdar2011PRL}. Seen from the target, the searcher is then a static absorbing obstacle at the origin, and $Q$ diffuses with $D_t$ away from it. Matching this outer problem to the stationary inner solution gives
\begin{equation}
Q(x,y,t)\simeq\frac{h(x,y)}{\sqrt{\pi D_t t}},\qquad A=\frac{h(0,L)}{\sqrt{\pi D_t}},
\label{eq:zeromode}
\end{equation}
where $h$ is the zero mode of the operator in Eq.~\eqref{eq:backward}: it vanishes on $x=y$ and grows as $h(0,y)\simeq|y|-a$ for $|y|\to\infty$~\cite{SM}. The length $a$ has a transparent meaning: a target diffusing outside an absorbing interval $[-a,a]$ has, at late times, exactly this survival probability~\cite{Redner2001}. The resetting searcher thus acts as an effective trap of half-width $a$. It follows that $\langle\min(T,t)\rangle\simeq2A\sqrt t$.

Figure~\ref{fig:survival}(b) confirms these predictions. The numerical solution of Eq.~\eqref{eq:backward} and the simulations agree over five decades in $Q$. Both approach $A\,t^{-1/2}$, with $A$ obtained from a single sparse linear solve for $h$, and the truncated mean grows as $\sqrt{t_{\max}}$. For $\delta=0.01$, by contrast, the tail carries so little weight ($A\approx10^{-4}$) that the truncated mean appears to saturate at the fixed-target value over the whole window: the divergence is hidden.

\begin{figure}[t]
\includegraphics[width=\columnwidth]{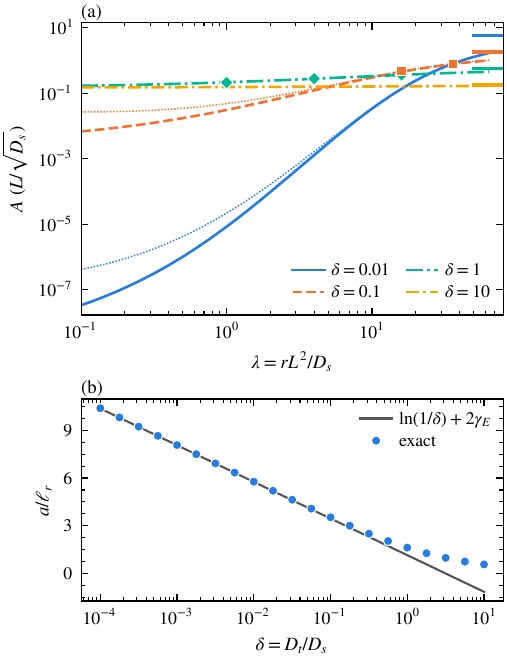}
\caption{(a) Tail amplitude $A$ of $Q(t)\simeq A\,t^{-1/2}$ versus $\lambda$, from the zero mode of the backward operator (lines), the quasi-static prediction~\eqref{eq:Aqs} for $\delta\le0.1$ (thin dotted), and Monte Carlo (symbols); bars at the right edge mark the pinned-searcher limit $A\to1/\sqrt{\pi\delta}$. (b) Effective trap size $a$, in units of $\ellr=\sqrt{D_s/r}$, versus $\delta$: exact (symbols) and Eq.~\eqref{eq:trap} (line).}
\label{fig:amplitude}
\end{figure}

\textit{Slow targets.}---This hiding becomes quantitative for $\delta\ll1$. The target then barely moves while the searcher relaxes, so it experiences a position-dependent capture rate. We take this rate to be the inverse MFPT of a resetting searcher to a fixed point~\cite{EvansMajumdar2011PRL}, $k(y)=r/(e^{|y|/\ellr}-1)$, which is accurate for $|y|\gg\ellr$, where the first-passage time is nearly exponential. The zero mode then solves $D_t h''=k(y)h$. With $k\simeq re^{-|y|/\ellr}$ the solution is a Bessel function, $h(y)=2\ellr K_0(2\delta^{-1/2}e^{-|y|/2\ellr})$, whose large-$|y|$ expansion gives
\begin{equation}
a=\ellr\left[\ln(1/\delta)+2\gamma_E\right],
\label{eq:trap}
\end{equation}
with $\gamma_E$ Euler's constant. The amplitude follows as
\begin{equation}
A\simeq\frac{2\ellr}{\sqrt{\pi D_t}}\,K_0\!\left(\frac{2e^{-\sqrt\lambda/2}}{\sqrt\delta}\right)\propto\exp\!\left(-\frac{2e^{-\sqrt\lambda/2}}{\sqrt\delta}\right),
\label{eq:Aqs}
\end{equation}
where the last form holds when the target starts inside the trap, $L\ll a$. Figure~\ref{fig:amplitude}(b) shows that Eq.~\eqref{eq:trap} agrees with the exact $a$ to within $0.3\%$ for $\delta\le10^{-2}$ and $2\%$ at $\delta=0.1$. Equation~\eqref{eq:Aqs} reproduces $A$ within $5\%$ for $\lambda\gtrsim10$ and $\delta\le0.1$ [Fig.~\ref{fig:amplitude}(a)]; at smaller $\lambda$ the target starts within about $\ellr$ of the reset point, where the quasi-static rate is inaccurate. The one-dimensional reduction even reproduces the full $Q(t)$ over six decades in time~\cite{SM}.

Equation~\eqref{eq:Aqs} makes the singular nature of the fixed-target limit explicit. For every $\delta>0$ the mean is infinite, but the weight of the tail vanishes faster than any power of $\delta$, so perturbation theory around $\delta=0$ fails at all orders. Comparing $2A\sqrt t$ with the finite fixed-target MFPT $T_0=(e^{\sqrt\lambda}-1)/\lambda$ (in units of $L^2/D_s$)~\cite{EvansMajumdar2011PRL} gives the time beyond which the divergence dominates any empirical mean, $t_\times\sim(T_0/2A)^2$. At $\lambda=2$ this is $t_\times\approx2\times10^2\,L^2/D_s$ for $\delta=0.1$ but $\approx7\times10^7\,L^2/D_s$ for $\delta=0.01$. Increasing $\lambda$ raises $A$ monotonically toward the pinned-searcher value $1/\sqrt{\pi\delta}$, because a tightly tethered searcher lets the target escape.

\begin{figure}[t]
\includegraphics[width=\columnwidth]{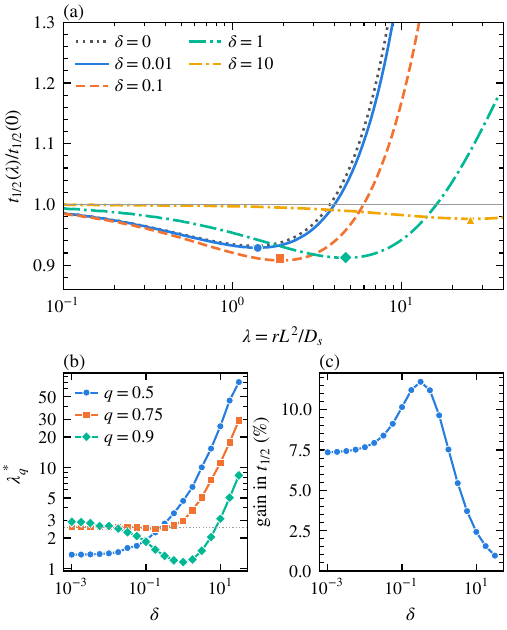}
\caption{(a) Median capture time relative to no resetting, $t_{1/2}(\lambda)/t_{1/2}(0)$, with $t_{1/2}(0)=1.0991\,L^2/(D_s+D_t)$; symbols: Monte Carlo at the optimum ($N=10^{6}$). (b) Optimal resetting rate $\lambda^*_q$ minimizing the $q$ quantile of $T$ (for $q\lesssim0.3$ the optimum is $\lambda^*_q=0$); dotted line: fixed-target MFPT optimum $\lambda^*=2.5396$. (c) Gain $t_{1/2}(0)/t_{1/2}(\lambda^*)-1$ in the median capture time.}
\label{fig:median}
\end{figure}

\textit{Typical times.}---Since the mean is no longer a useful figure of merit, we optimize quantiles instead. Without resetting the capture time of the relative coordinate gives $t_{1/2}(0)=L^2/[4(D_s+D_t)\,\mathrm{erfc}^{-1}(1/2)^2]\approx L^2/(D_s+D_t)$, where $\mathrm{erfc}$ is the complementary error function. Resetting lowers the median for all $\delta$, with a well-defined optimum [Fig.~\ref{fig:median}(a)]. Event-driven simulations at the optimum agree with the numerical solution to within $0.3\%$. The optimal rate $\lambda^*_{1/2}$ rises from $1.37$ for a fixed target to $4.7$ at $\delta=1$ and $26$ at $\delta=10$ [Fig.~\ref{fig:median}(b)]. For $\delta\gtrsim1$ it follows $\lambda^*_{1/2}\simeq2.3\,(1+\delta)$ to within $7\%$, i.e., $r^*\simeq2.5/t_{1/2}(0)$: once the target dominates the relative motion, the optimal reset period is a fixed fraction of the typical capture time. The gain is nonmonotonic in $\delta$ [Fig.~\ref{fig:median}(c)]: $7.3\%$ for a fixed target, a maximum of $11.7\%$ near $\delta\approx0.3$, and a decay to $\approx1\%$ for $\delta\gtrsim30$. The optimum depends on the quantile [Fig.~\ref{fig:median}(b)]. For $q\lesssim0.3$ resetting never helps, since early captures come from direct, unreset paths. For $q=0.75$ and small $\delta$ the optimum sits close to the fixed-target MFPT value $2.54$, while for $q=0.9$ it dips near $\delta\simeq1$, where the late quantiles are controlled by the tail amplitude of Fig.~\ref{fig:amplitude}(a).

\begin{figure}[t]
\includegraphics[width=\columnwidth]{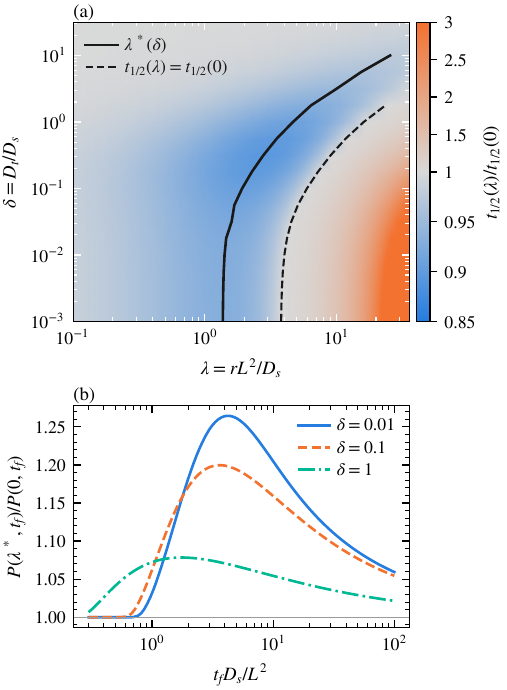}
\caption{(a) Landscape of $t_{1/2}(\lambda,\delta)/t_{1/2}(0,\delta)$ (blue: resetting accelerates the typical search), with the optimum $\lambda^*(\delta)$ (solid) and the boundary beyond which resetting slows the search (dashed). (b) Gain in the probability of capture within a window $t_f$ at the optimal rate $\lambda^*(t_f)$ (equal to 1 where the optimum is $\lambda^*=0$).}
\label{fig:landscape}
\end{figure}

Figure~\ref{fig:landscape}(a) summarizes the median in the $(\lambda,\delta)$ plane. Resetting accelerates the typical search in a band bounded by a break-even rate $\lambda_c(\delta)$, which grows from $3.8$ for $\delta\to0$ with target mobility. Beyond it, resetting keeps pulling the searcher back faster than the target can be reached. A complementary figure of merit is the probability $P(\lambda,t_f)=1-Q(t_f)$ of capture within a finite window [Fig.~\ref{fig:landscape}(b)]~\cite{Belan2018}. At the optimal rate it rises by up to $26.5\%$ for $\delta=0.01$ (at $t_f\approx4\,L^2/D_s$), by $20\%$ for $\delta=0.1$, and by $8\%$ for $\delta=1$. For $\delta\le0.1$ and short windows, $t_f\lesssim0.6$--$0.75\,L^2/D_s$, resetting does not help, and above this threshold the optimal rate rises steeply from zero~\cite{SM}; for $\delta=1$ it helps for all windows shown.

\textit{Discussion.}---Resetting the searcher alone cannot make the mean capture time of a free target finite. The divergence comes from the target's unbounded excursions, not from the searcher, and Eq.~\eqref{eq:bound} relies only on the searcher's range growing more slowly than $\sqrt t$. It therefore extends to any resetting protocol whose inter-reset times have a finite mean and to any finite number of resetting searchers. Conversely, a finite mean is restored only by acting on the target, by resetting it~\cite{SinghSingh2022} or confining it~\cite{Taitelbaum2026}. In higher dimensions the same picture of a trap of size $\sim a$ predicts survival $\sim1/\ln t$ in $d=2$ and a finite escape probability in $d=3$~\cite{Redner2001}. The quantitative content of our results lies in the trap size~\eqref{eq:trap} and the essential singularity~\eqref{eq:Aqs}. Together they explain why a slow target looks perfectly ``findable'' in any finite simulation or experiment while its mean capture time is infinite. Optical-tweezer realizations of resetting~\cite{TalFriedman2020,Besga2020}, with a second, freely diffusing colloid as the target, could test these predictions directly. For practical search design, the relevant targets are quantiles and finite-time success probabilities, which remain optimizable and are maximally improved by resetting when the target is moderately mobile.

\begin{acknowledgments}
The author used Claude (Anthropic) to assist with code development and with drafting the manuscript; all results and text were checked by the author.
\end{acknowledgments}

\textit{Data availability.}---The code (Python package \texttt{mtsr}) that generates all data and figures is available from the author upon reasonable request.

\bibliography{references}

\end{document}